\documentclass[10pt,conference]{IEEEtran}
\usepackage[T1]{fontenc}
\usepackage{url}
\usepackage{xcolor}
\usepackage{tikz}
\usetikzlibrary{positioning,calc,arrows.meta}
\usepackage[hidelinks]{hyperref}
\usepackage{tcolorbox}
\tcbuselibrary{breakable}
\DeclareRobustCommand{\summarybox}[1]{%
\begin{tcolorbox}[
    breakable,
    boxrule=.5pt,
    left=3pt,
    right=3pt,
    top=1pt,
    bottom=1pt,
    before skip=5pt,
    after skip=5pt,
    colback=black!5!white,
    colframe=black!75!black
    ]
    #1
\end{tcolorbox}
}

\title{Human-in-the-Loop Is Dead\\[0.1em]\huge A Vision for the Human Role in Software Development}

\author{
\IEEEauthorblockN{Daniel Plan\"otscher\IEEEauthorrefmark{1},
Moritz Mock\IEEEauthorrefmark{1},
Barbara Russo\IEEEauthorrefmark{1},
Andrea Janes\IEEEauthorrefmark{1},
Xiaofeng Wang\IEEEauthorrefmark{2}}
\IEEEauthorblockA{\IEEEauthorrefmark{1}Faculty of Engineering, Free University of Bozen-Bolzano, Bolzano, Italy}
\IEEEauthorblockA{\IEEEauthorrefmark{2}LUT School of Engineering Sciences, LUT University, Lappeenranta, Finland}
\IEEEauthorblockA{\{dplanoetscher,momock,brusso,ajanes\}@unibz.it, xiaofeng.wang@lut.fi}
}

\begin{document}

\maketitle

\begin{abstract}
% What is the problem
Generative AI (GenAI) supports many software development tasks, such as refining user stories, estimating effort, and generating code and tests, which increases development output in practice.
% Why is it a problem
Developers check every step GenAI takes, known as human-in-the-loop, and thereby remain in control of the product and accountable for it, which keeps software development \textit{human-first}. As output grows, however, this checking can lead to cognitive overload and might become infeasible. Some practitioners have therefore begun to automate the verification as well, in what they call \textit{software factories}. Since humans then no longer need to check every step, it becomes unclear how software development can still be \textit{human-first}.
% Vision
In this vision paper, we explore this question through a thought experiment, in which an imagined company builds the same feature first with a Scrum team that uses GenAI as an assistant and then with a \textit{software factory}.
% What will change
From this comparison, we envision \textit{human-first} software development without human-in-the-loop, in which humans remain in control by working out with customers what is built and by designing the \textit{software factory} that builds it. We then discuss the open questions that this vision raises.
\end{abstract}


\section{Introduction}
\label{sec:introduction}
GenAI has become part of everyday software development, with about half of all professional developers using AI tools daily\footnote{\url{https://survey.stackoverflow.co/2025/ai}}. It supports them in different parts of the development process, from refining user stories~\cite{zhang2024llm,dos2024ai} and estimating effort~\cite{bui2025llm,oftebro2027genai} to generating code and tests~\cite{ulfsnes2024transforming,MockRusso2026TDD,simaremare2024state}. As GenAI automates more of this process, the work of developers shifts from writing code themselves to reviewing and debugging the output~\cite{tomaz2026impacts,afroz2026fast}. Developers thereby stay in the loop and remain in control of the product by checking every step GenAI takes, from each iteration to the final output. This approach, known as human-in-the-loop, keeps software development \textit{human-first}.

\summarybox{We refer to \textit{human-first} as the principle that humans retain control over the product and its quality and remain accountable for both. In practice, this means deciding what to build based on needs and determining how to build it.}

However, as GenAI becomes more deeply integrated into software development, it can increase the volume of code and other artefacts developers must review~\cite{afroz2026fast}. Reviewing this growing output adds to developers’ cognitive load and can lead to cognitive overload~\cite{afroz2026fast,hassan2026towards}, making it increasingly difficult to sustain human oversight at every step.  Some practitioners have therefore begun to automate the verification as well, in what they call \textit{software factories}\footnote{Agentastic, ``What Is an AI Software Factory?'', \url{https://www.agentastic.dev/blog/what-is-an-ai-software-factory}}\textsuperscript{,}\footnote{McLean, ``2 Weeks Running an AI Software Factory'', \url{https://medium.com/@islandlife/2-weeks-running-an-ai-software-factory-0378e3ec52b1}}.

\summarybox{We refer to a \textit{software factory} as an automated system in which generative AI agents carry out a software development task from its specification through to a release-ready change to the software product. Specialised agents write code, develop automated tests, review the code, and perform any additional verification required.}

Once a \textit{software factory} builds and verifies the product, humans no longer need to check every step. However, checking is also how they have remained in control so far, so it becomes unclear how software development can still be \textit{human-first}. In this vision paper, we therefore explore this question through a thought experiment, in which an imagined company builds the same feature twice, first with human-in-the-loop, where a Scrum team uses GenAI as an assistant, and then with a \textit{software factory}. By comparing the two scenarios, we envision \textit{human-first} software development without human-in-the-loop, where humans remain in control by deciding what the \textit{software factory} builds and by designing how it builds it. We then discuss the open questions that this vision raises.

\section{Thought Experiment}
\label{sec:vision}
We follow one feature through two scenarios, in which a company builds it first with a Scrum team and human-in-the-loop and then with a \textit{software factory}. The feature is an invoice export for the company's invoicing tool, requested by a customer's accountant who copies each month's invoices into their accounting software by hand. We chose it because its errors are inconvenient but cause no harm.
\begin{figure}[t]
\centering
% Kanban boards: (a) humans move cards during sprints; (b) agents move ready cards continuously. Grey = agents, white = humans.
\begin{tikzpicture}[
  font=\scriptsize,
  col/.style={draw, rounded corners=1pt, minimum height=0.46cm, text width=1.22cm, align=center, inner sep=0.5pt, font=\fontsize{6.5}{7.5}\selectfont},
  humans/.style={col, fill=white},
  agents/.style={col, fill=black!15},
  sub/.style={text width=1.30cm, align=center, font=\fontsize{5.5}{6.3}\selectfont, inner sep=0pt, anchor=north},
  lab/.style={font=\scriptsize\bfseries, anchor=west, inner sep=0pt},
  flow/.style={-{Stealth[length=2.2pt,width=2.2pt]}, line width=0.4pt, shorten <=0.6pt, shorten >=0.6pt},
  person/.pic={\fill (0,0.19) circle (0.055); \fill (-0.095,0) arc (180:0:0.095) -- cycle;},
  assistant/.pic={\draw[fill=purple!50, line width=0.4pt] (-0.085,0.02) rectangle (0.085,0.17); \fill (-0.035,0.105) circle (0.013); \fill (0.035,0.105) circle (0.013); \draw[line width=0.4pt] (0,0.17) -- (0,0.22); \fill (0,0.235) circle (0.017);},
  agent/.pic={\draw[fill=orange!70, line width=0.4pt] (-0.085,0.02) rectangle (0.085,0.17); \fill (-0.035,0.105) circle (0.013); \fill (0.035,0.105) circle (0.013); \draw[line width=0.4pt] (0,0.17) -- (0,0.22); \fill (0,0.235) circle (0.017);}
]
\def\dx{1.44}
% (a) today: humans in every column, GenAI assistant next to them where they use it
\node[lab] at (-0.62,0.75) {(a) Human-in-the-Loop};
% columns sit above their counterparts in (b); no column above In verification
\foreach \i/\x/\t/\d in {0/0/Backlog/{stories by product owner with GenAI}, 1/1/To do/{chosen in sprint planning}, 2/2/In progress/{developer with coding assistant}, 3/4/In review/{GenAI reviewer, peer, then product owner}, 4/5/Done/{story accepted}}{
  \node[humans] (a\i) at (\x*\dx,0) {\t};
  \node[sub] at ([yshift=-2pt]a\i.south) {\d};
}
\foreach \i [evaluate=\i as \j using int(\i+1)] in {0,...,3}{ \draw[flow] (a\i.east) -- (a\j.west); }
\pic at ([yshift=3pt]a1.north) {person};
\foreach \i in {0,2}{ \pic at ([xshift=-4pt,yshift=3pt]a\i.north) {person}; \pic at ([xshift=5pt,yshift=3pt]a\i.north) {assistant}; }
\pic at ([xshift=-9pt,yshift=3pt]a3.north) {person}; \pic at ([xshift=0pt,yshift=3pt]a3.north) {assistant}; \pic at ([xshift=9pt,yshift=3pt]a3.north) {person};
% (b) with a software factory: agents run To do -> In progress -> In verification, and release
\node[lab] at (-0.62,-1.14) {(b) Software Factory};
\foreach \i/\t/\d/\s in {0/Backlog/{requests, worked out with the customer}/humans, 1/To do/{ready tasks, picked up by agents}/agents, 2/In progress/{coding agent and automated checks}/agents, 3/{\fontsize{5.6}{6.5}\selectfont In verification}/{simulated users, reliability, security}/agents, 4/Approval/{product engineer approves features}/humans, 5/Done/{released automatically}/humans}{
  \node[\s] (b\i) at (\i*\dx,-2.3) {\t};
  \node[sub] (s\i) at ([yshift=-2pt]b\i.south) {\d};
}
\foreach \i [evaluate=\i as \j using int(\i+1)] in {0,...,4}{ \draw[flow] (b\i.east) -- (b\j.west); }
\pic at ([xshift=-4pt,yshift=3pt]b0.north) {person}; \pic at ([xshift=5pt,yshift=3pt]b0.north) {assistant};
\pic at ([yshift=3pt]b4.north) {person};
\pic at ([yshift=3pt]b1.north) {agent};
\pic at ([xshift=-9pt,yshift=3pt]b2.north) {agent};
\pic at ([xshift=4pt,yshift=3pt]b3.north) {agent}; \pic at ([xshift=12pt,yshift=3pt]b3.north) {agent};
% feedback loop, above the icons and away from them
\draw[flow, densely dashed, rounded corners=3pt] ([xshift=-8pt]b3.north) -- ++(0,0.5) -| node[pos=0.25, above, font=\fontsize{5.5}{6}\selectfont, inner sep=0.5pt] {feedback} ([xshift=6pt]b2.north);
% software factory boundary reaches the midpoints of the adjacent arrows
\coordinate (factoryleft) at ($(b0.east)!0.5!(b1.west)$);
\coordinate (factoryright) at ($(b3.east)!0.5!(b4.west)$);
\draw[densely dotted, rounded corners=2pt] ($(factoryleft |- b1.north)+(0,0.7cm)$) rectangle ($(factoryright |- s3.south)+(0,-2pt)$);
\node[font=\fontsize{5.5}{6}\selectfont, anchor=north west, inner sep=1.5pt] at ($(factoryleft |- b1.north)+(0,0.7cm)$) {\textit{software factory}};
% continuous monitoring after release: errors from the live application return as new cards in To do
\coordinate (loopy) at ($(s3.south)+(0,-0.32cm)$);
\draw[flow, densely dashed, rounded corners=3pt] (s5.south) |- node[pos=0.75, below, font=\fontsize{5.5}{6}\selectfont, inner sep=1pt] (monlab) {monitoring: errors become new tasks} (s1.south |- loopy) -- ($(s1.south)+(0,-1pt)$);
\end{tikzpicture}
\caption{The feature's path through both boards. Purple robots are GenAI assistants. Orange robots are autonomous agents, which run the grey columns. Dashed arrows show problems returning to them.}
\label{fig:boards}
\end{figure}
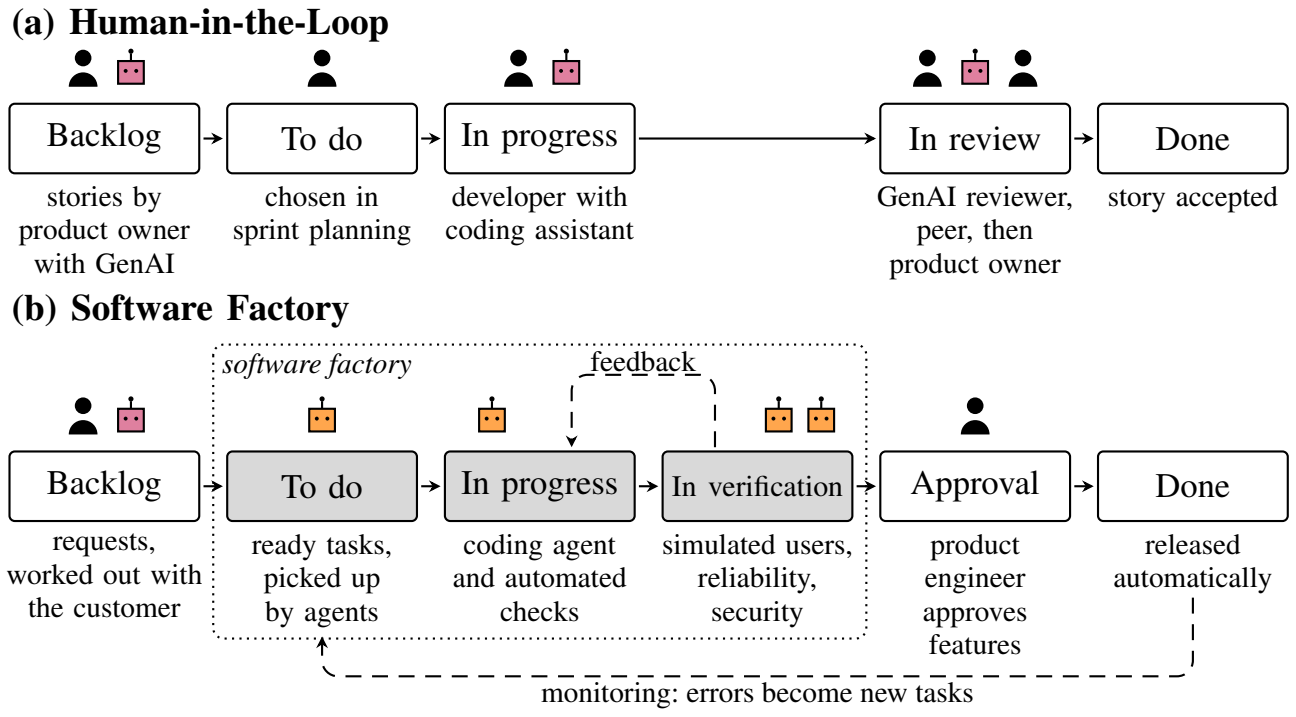

\subsection{Human-in-the-Loop}
\label{sec:today}
In the first scenario, the company organises its development in a Scrum team, a common approach to software development~\cite{hoda2018rise}. The team works in two-week sprints and includes a product owner, a UX designer, several developers, and a Scrum Master. In all its work, the team uses GenAI as an assistant and follows a human-in-the-loop approach, in which a human checks every step.

Before a sprint, the product owner turns incoming requests into user stories and places them in the \textit{Backlog} of the team's Kanban board, which tracks each piece of work as a card from idea to release (Fig.~\ref{fig:boards}a). For the accountant's request, they describe the need to a GenAI assistant and refine its draft together with it until the story and its acceptance criteria capture what the accountant needs, \textit{e.g.,} that the exported file must import into the accounting software without errors. Based on this story, the UX designer refines a GenAI-generated export screen. In sprint planning, the team then selects the export story and estimates it with suggestions from GenAI, moving its card from the \textit{Backlog} to \textit{To do}.

During the sprint, one of the developers moves the export card to \textit{In progress} and gives the story to a coding assistant, which implements the export and its tests. Because the story leaves some details open, such as how the accounting software expects dates and amounts, the first version does not fully work. The developer therefore adds the missing details and works with the assistant until the export works. They then go through the code, adjust it where needed and open a pull request. While the card waits in \textit{In review}, a GenAI reviewer comments on the code, and a fellow developer then reads it themselves, using these comments only as a starting point, before approving it. Once the feature is merged, the product owner tests it against the acceptance criteria by exporting a month of invoices and importing the file into the accounting software, and accepts the story when the import works, so that its card moves to \textit{Done} and the export is released at the end of the sprint. The developer who built the export and the colleague who approved it are thus accountable for its code, while the product owner is accountable for the feature they accepted. Having read the code, both developers also keep a working understanding of how the system is built. After trying the export, the accountant asks for credit notes to be included as well, which becomes a new story for the backlog.

\subsection{\textit{Software Factory}}
\label{sec:future}
In the first scenario, every change waits for a developer to read it. As GenAI becomes standard in the team's work and generates more and more changes, reviewing them in \textit{In review} becomes the bottleneck of the whole workflow. In the second scenario, we therefore imagine that the company builds the export with a \textit{software factory}, in which documented conventions guide the quality of the code and agents verify its reliability and security in parallel, so that changes no longer wait for developers to read them and tasks are worked through faster.

In this scenario, each project has one or two product engineers, who work out with customers what to build, while platform engineers build and run the \textit{software factory} for all projects, deciding, for example, which models its agents use and how many resources they may spend. The export feature starts with a product engineer picking up the accountant's request from the \textit{Backlog} (Fig.~\ref{fig:boards}b) and sitting down with the accountant to understand their needs. Together, they work through how the accountant handles invoices today and which data the accounting software expects, while the product engineer turns these ideas into a clickable prototype with GenAI. The product engineer then plans with other engineers how the feature fits into the existing architecture and how it should be tested. From this, the product engineer writes a specification with GenAI. Once the accountant has tried the prototype and agrees, the product engineer moves the card, together with the specification and the prototype, to \textit{To do}. From there, a coding agent picks it up by itself, moves it to \textit{In progress} and builds the export and its automated tests, following the conventions the platform engineers have defined and a knowledge base about the system, and reworks it until all checks pass, such as its tests and code-quality rules. It then moves the card to \textit{In verification}, where testing agents that the platform engineers have set up examine the result. Some act as simulated users who export invoices with different inputs and import the file the way the accountant would, while reliability agents look for edge cases, such as a month without invoices or one with thousands. A security agent, in addition, checks that customers can only export their own invoices. Whenever an agent finds a problem, the coding agent fixes it and the checks run again.

Once all checks and tests pass, the card moves to \textit{Approval}. The \textit{software factory} presents the change with screenshots of the new export, explains how it can be used and summarises the main technical decisions together with the results of all checks and tests\footnote{Example: \url{https://github.com/danielplan/software-factory-core/pull/11}}. The product engineer reads this description and checks the screenshots only for clear misalignments with the prototype. They do not read the code and trust the result, since the agents have verified it and problems that appear later are repaired automatically. By approving it, they become accountable for what was built, whereas the platform engineers are accountable for how the \textit{software factory} builds it. Once the product engineer approves it, the export is released the same day. The accountant starts using it and soon asks for credit notes as well, which the product engineer adds to the \textit{Backlog}.

A month later, a large customer exports several years of invoices at once, far more than the reliability agents tested, and the export times out. Automated monitoring detects the error and adds it to \textit{To do} as a new card, which the \textit{software factory} fixes and verifies like any other change. The platform engineers then extend the verification to the data sizes of the largest customers, so that this kind of problem is caught in every future change.

\section{Conclusion}
\label{sec:conclusion}
The thought experiment illustrates how the role of humans can change in an Agile software company (Fig.~\ref{fig:boards}). In a Scrum team, developers build the product with GenAI and, following a human-in-the-loop approach, check each step it takes. As GenAI makes more changes, the volume of output to review grows, potentially making this checking infeasible. With the \textit{software factory}, by contrast, agents build and check the product, while humans take on two roles. Product engineers work directly with customers to understand their needs, decide what to build, and shape the solution, including how it fits into the system architecture, while platform engineers design the \textit{software factory} that builds it, from the architecture of its agents to the models and computing resources it uses, balancing these choices against the quality of its output. As a result, the company does not merely adopt GenAI within its existing processes~\cite{ismail2026agile,tomaz2026impacts} but undergoes an AI transformation~\cite{tavantzis2025unpacking}, replacing sprints and Scrum roles with these new roles and a continuous flow of work organised around GenAI.

We argue that software development with a \textit{software factory} remains \textit{human-first}, even without human-in-the-loop, because humans retain control of the product and remain accountable for it through two roles. Product engineers work with customers to understand their needs and design the high-level solution; they decide what to build and how it should fit into the product. They approve each feature and are accountable for its value to users. Platform engineers shape how the product is built by defining the \textit{software factory}'s architecture, conventions, and checks, including the quality standards its output must meet. They are accountable for the \textit{software factory} and the way it builds the product. Accountability therefore shifts from reviewing each piece of code to guiding the product and designing the system that builds it.

This vision, however, raises three sets of open questions. The first concerns what is built. How does the role of product engineers change when a \textit{software factory} builds the product? How complete must a specification be for agents to implement it without further clarification? As the \textit{software factory}'s output grows, can product engineers continue to approve every feature, or does approval become a bottleneck? What evidence do they need to approve a feature without reading its code?

The second concerns how the product is implemented. What conventions and checks does a \textit{software factory} require so that the product reaches the expected quality? Which qualities are difficult to verify automatically? Under which conditions can platform engineers rely on these checks without any human reading the code? How can they determine whether a change to the \textit{software factory} improves the product?

The third concerns the humans behind these roles. How do product engineers and platform engineers collaborate when a required feature conflicts with the conventions of the \textit{software factory}? Who is accountable when a feature passes all checks, is approved, and still harms a user? How do humans acquire the expertise for these roles if they no longer write or review code themselves? How do they maintain a sufficient understanding of the product to intervene when the \textit{software factory} fails? Do they still perceive their work as meaningful when they no longer build the product themselves?

In conclusion, this paper has presented the \textit{software factory} as one possible approach to automating software development. The questions it raises, however, are broader; as GenAI takes on more of the work, how can people continue to guide what is built, ensure it meets the needs it is meant to serve, and remain accountable for the result? These responsibilities may be organised differently as development changes, but they remain central to \textit{human-first} software development.

\section*{Acknowledgment}
Moritz Mock is funded by the European Union- Next Generation EU, Mission 4 Component 1 CUP I52B23000570003. 

\bibliographystyle{IEEEtran}
\bibliography{ref}

\end{document}